\documentclass{article}
\usepackage[a4paper,margin=3.5cm]{geometry}
\usepackage{stackengine,graphicx}
\usepackage{tikz,float}
\usetikzlibrary{shapes.geometric, arrows, positioning}
\usetikzlibrary{shapes,arrows,automata,positioning}
\usepackage{mathtools}
\usepackage{amsthm, amsmath, amsfonts, amssymb}
\usepackage[colorlinks=true, allcolors=blue]{hyperref}
\newcommand{\eps}{\epsilon}
\renewcommand{\frak}[1]{\mathfrak{#1}}
\newcommand{\bff}[1]{\textbf{#1}}

\newcommand{\pair}[1]{\langle #1 \rangle} 
\renewcommand{\tt}[1]{\texttt{#1}}
\newcommand{\bb}[1]{\mathbb{#1}}
\renewcommand{\cal}[1]{\mathcal{#1}}

\theoremstyle{definition}
\newtheorem{thm}{Theorem}[section]
\newtheorem{defn}[thm]{Definition}

\newtheorem{exmp}[thm]{Example}
\newtheorem{prop}[thm]{Proposition} 
\newtheorem{rmrk}[thm]{Remark}

\newtheorem{lemm}[thm]{Lemma}
\newtheorem{cor}[thm]{Corollary}
\begin{document}

\title{\Huge The monotone polynomial-time hierarchy}
\author{Eduardo Skapinakis\\
{\small eduardo.skapinakis@uni-tuebingen.de}\\
{\small Carl Friedrich von Weizs{\"a}cker Zentrum, Universit{\"a}t T{\"u}bingen}\\
{\small Center for Mathematics and Applications (NOVA Math), NOVA FCT}
}
\maketitle

\begin{abstract}
The monotone polynomial-time hierarchy \bff{mPH} is the monotone analogue of the polynomial-time hierarchy \bff{PH}.
In this paper, we introduce three characterizations of \bff{mPH}, based on logical operators, on alternating Turing machines and on oracle Turing machines. As it turns out, a natural construction of \bff{mPH} via relativization does not work: $\bff{mNP}^\bff{mNP} = \bff{mNP}$.
We apply this result to improve a recent recursion-theoretic characterization of \bff{mNP}.\\[0.1cm]
\textit{Keywords:} Monotone complexity; positive computation; polynomial-time hierarchy; relativization.
\end{abstract}

\maketitle
\tableofcontents
\newpage
\section{Introduction}
Monotone Complexity is a branch of Complexity Theory focusing on computational models to which \textit{monotonicity} restrictions are imposed. 
Starting with Andreev and Razborov's lower bounds on monotone circuits\footnote{For earlier work on monotone complexity see e.g., \cite{tiekenheinrich:84}.} \cite{andreev:85,razborov:85,razborov:85b}, a variety of results in monotone Complexity have been proven \cite{tardos:88,karchmer:88,raz:97}, whose non-monotone counterparts remain open problems (see e.g. \cite[Section $2.6$]{grigni:92} for an overview).
To unify monotone separations under a \textit{theory of monotone complexity}, Grigni and Sipser \cite{grigni:91,grigni:92} initiated a line of research to define various positive models of computation.

For $\bff{C}$ a complexity class, denote by $\bff{mC}$ the sets in $\bff{C}$ which are monotone (details in Section \ref{sec:background}).
Separating \bff{mP} from \bff{mNP} would imply that $\bff{P}\neq\bff{NP}$. However, the results of \cite{andreev:85,razborov:85,razborov:85b} (see also the recent \cite{cavalar:26}) prove something weaker. The class of problems computable by (\bff{P}-uniform) monotone polynomial-sized circuits is strictly contained in \bff{mP}, which is contained in \bff{mNP}.
The first class is called \bff{posP}, and its separation from \bff{mNP} does not automatically imply that $\bff{P}\neq\bff{NP}$, but rather that $\bff{posP}\subsetneq\bff{mP}\subseteq \bff{mNP}$.
Similar lower bounds have been improved to even when circuits are allowed $(1/6) \log \log n$ negation gates \cite{amano:05} (see also \cite{jukna:04}). If a separation is achieved when $O(\log n)$ negation gates are allowed, then $\bff{P}\neq\bff{NP}$.\footnote{Any \bff{P}-uniform circuit family is equivalent to another \bff{P}-uniform circuit family where each circuit $C_n$ contains at most $O(\log n)$ negation gates \cite{fischer:75}.}

In this paper we study different ways of characterizing the monotone polynomial-time hierarchy \bff{mPH} and monotone polynomial space \bff{mPSPACE}.
This is achieved by generalizing a construction from \cite{skapinakis:26}, which is intended to allow non-deterministic models of computation to guess a bit $i$ and its negation $\neg i$, without using ``negative operations'' explicitly.

In \cite{skapinakis:26}, this construction was used to characterize the monotone class \bff{mNP} as a function algebra (see Section \ref{sec:application}) and via positive non-deterministic Turing machines. Here, we extend the approach started in \cite{skapinakis:26} to logical operators, positive alternating computation models and positive relativized models.

The goal is to present monotone complexity from the perspective of various simple models of computation, showing that there is still fertile ground to study structural relations between the monotone versions of complexity classes we are interested in.
\section{Background}\label{sec:background}
\subsection{Computation models and complexity classes}\label{sec:computation_models}
We recall the necessary definitions on computation models. For further background see \cite{balcazar:88,balcazar:90,arora:16}.

Let $\bb{W} = \{0,1\}^*$ be the set of $0$-$1$ words.
Given $x\in\bb{W}$, $|x|$ denotes the number of bits of $x$ and, for $0\leq i<|x|$, $x(i)$ denotes the $i$th bit of $x$, counting from the right (so $x = x(|x|-1)\cdots x(1)x(0)$).\footnote{This notation avoids confusing different words $x_0,x_1\in\bb{W}$ with the bits $0$ and $1$ of $x$, denoted by $x(0)$ and $x(1)$.} If $i<0$ or $i\geq |x|$, then $x(i) := \eps$.
We abbreviate $x_1,\dots,x_k\in\bb{W}$ as $\vec{x}\in\bb{W}^k$, and denote $(|x_1|,\dots,|x_k|)$ by $|\vec{x}|$.

A complexity class will be denoted by a bold font, as $\bff{C}$. It consists of a class of sets, whose membership problem can be decided under given resource constraints. 
Given a complexity class \bff{C}, we denote by $\bff{coC}:=\{A^c\,:\,A\in\bff{C}\}$ the complement class of $\bff{C}$.

We consider Turing machines over the alphabet $\Sigma = \{\triangleright,\square,1,0\}$.
We call $\Box$ the ``blank'', and $\triangleright$ the ``beginning of the tape marker'', the first symbol on each tape of the Turing machine, which cannot be changed, and which forces a machine head reading it to move to the right.

\begin{defn}\label{def:turing_machine}
A $k$-tape Turing machine (${TM}$) is a tuple ${M}=(Q,\delta,q_0,q_a,q_r)$ where:
\begin{enumerate}
\itemsep0em
    \item $Q$ is a finite set of non-final states. $q_0\in Q$ is the starting state and $q_a,q_r\notin Q$ the acceptance and rejection states, respectively
    \item $\delta\subseteq Q\times \Sigma^k \times (Q\cup\{q_a,q_r\})\times (\Sigma\times\{L ,S ,R\} )^k$ is the transition \textit{relation}, which controls the behaviour of ${M}$ (the movement of the heads and which symbols they write)\\
    $L ,S $ and $R$ represent the head-moves ``left'', ``stay'' and ``right''.
\end{enumerate}
\end{defn}
We consider that a $k$-tape $TM$ $M$, on input $x_1,\cdots,x_n\in\bb{W}$, is initialized by:
\begin{itemize}
\itemsep0em
    \item setting the heads' position to the start symbol $\triangleright$ on all tapes;
    \item setting the state to $q_0$;
    \item initializing the $1$st tape (the input tape) to $\triangleright x_1\square \cdots\square x_n \square^\omega$, and the remaining tapes to $\square^\omega$.
\end{itemize}

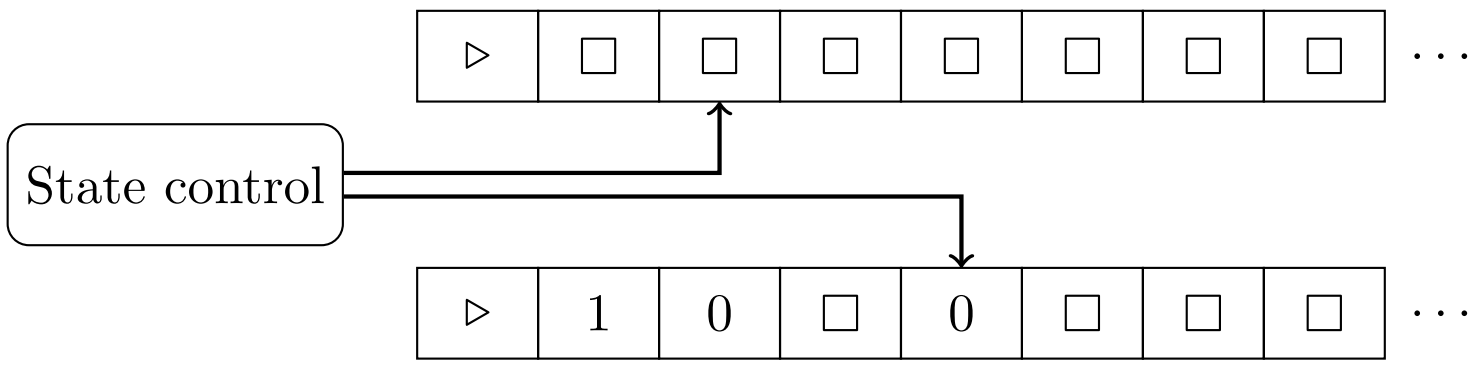
\begin{figure}[H]
\centering
\begin{tikzpicture}[
    cell/.style={draw, minimum width=0.8cm, minimum height=0.6cm, outer sep=0pt},
    head/.style={draw, rounded corners, minimum width=1cm, minimum height=0.8cm}
]

\node[cell] (tape1-0) at (0,0.5) {$\triangleright$};
\foreach \x in {1,...,7} {
    \node[cell] (tape1-\x) at (\x*0.8cm, 0.5) {$\square$};
}
\node at (6.4cm,0.5) {$\dots$};

\node[cell] (tape2-0) at (0,-1.2) {$\triangleright$};
\node[cell] (tape2-1) at (0.8,-1.2) {$1$};
\node[cell] (tape2-2) at (1.6,-1.2) {$0$};
\node[cell] (tape2-3) at (2.4,-1.2) {$\square$};
\node[cell] (tape2-4) at (3.2,-1.2) {$0$};
\foreach \x in {5,...,7} {
    \node[cell] (tape2-\x) at (\x*0.8cm, -1.2) {$\square$};
}
\node at (6.4cm,-1.2) {$\dots$};

\node[head] (head) at (-2,-0.35) {State control};

\draw[->,thick] (head.4) -| (tape1-2);
\draw[->,thick] (head.356) -| (tape2-4);
\end{tikzpicture}
\caption{\centering A $2$-tape Turing machine that received the input $(10,0)$ and is currently reading $0$ on the first tape and $\square$ on the second.}
\label{fig:turing_machine_diagram}
\end{figure}

A configuration of a $k$-tape $TM$ $M$ is a tuple in $Q\cup\{q_a,q_r\}\times \bb{W}^{2k}$, containing: the current state, the content of the tapes, and the position of the tape heads.
A configuration is accepting if it contains the state $q_a$, and rejecting if it contains the state $q_r$.

We denote by $\sigma_M(x)$ the initial configuration of $M$ on input $x$ and by $C_M$ the set of all configurations of $M$.
Given $\alpha,\beta\in C_M$, we write $\alpha\vdash\beta$ if the configuration $\beta$ can be reached from $\alpha$ in one transition.

\begin{defn}\label{def:deterministic_turing_machine}
A $k$-tape deterministic Turing machine (${DTM}$) is a Turing machine ${M}=(Q,\delta,q_0,q_a,q_r)$ for which
\begin{align*}
    &\delta: Q\times \Sigma^k \rightarrow (Q\cup\{q_a,q_r\})\times (\Sigma\times\{L ,S ,R\} )^k&
\end{align*}
is a \textit{function} (the transition function).
\end{defn}

The computation of a $DTM$ halts if it reaches the state $q_a$ or $q_r$. 
If it halts, $M$ accepts the input iff it reached the state $q_a$.
If $M$ has a designated output tape, its output is whatever is between $\triangleright$ and the first $\square$ of the output tape, when the computation terminates.
We may denote by $M(x_1,\cdots,x_n)$ the output of a machine $M$ on the input $(x_1,\cdots,x_n)$.

\begin{defn}\label{def:ntm}
A nondeterministic Turing machine (${NTM}$) is a Turing machine ${M}$, for which the transition relation $\delta$ is allowed to return a set of \textit{next configurations}.
The acceptance criterion of a $NTM$ is defined as follows: ${M}$ \textit{accepts} $\vec{x}$ if there is an accepting computation of ${M}(\vec{x})$, i.e., if there is a sequence $\sigma_{{M}}(\vec{x})\vdash \alpha_1\vdash\cdots\vdash \alpha_m$ (where $\sigma_{{M}}(\vec{x})$ denotes the initial configuration of $M$), for which $\alpha_m$ is an accepting configuration.
\end{defn}

A generalization of the ${NTM}$ is the Alternating Turing machine (${ATM}$), introduced in \cite{ashok:76,kozen:76,kozen:81}.

\begin{defn}\label{def:atm}
An ${ATM}$ is a Turing machine ${M}=(Q,\delta,q_0,q_a,q_r)$ for which the states of $Q$ are labelled with $\wedge$ or $\vee$, representing, respectively, universal and existential states.
To define the acceptance criterion of an ${ATM}$ ${M}$, define the following evaluation function $\tau_{{M}}:C_M\to\{0,1\}$ recursively:\footnote{There is the possibility that some computations of an ${ATM}$ do not terminate, but we may just take these as rejecting computations by having the machine reject whenever the computation time would exceed a given threshold.}
\begin{align*}
\tau_{{M}}(\alpha) =
\begin{cases}
    \bigwedge_{\alpha \vdash \beta} \tau_{{M}}(\beta) & \text{if } \alpha \text{ is universal} \\
    \bigvee_{\alpha \vdash \beta} \tau_{{M}}(\beta) & \text{if } \alpha \text{ is existential} \\
    1 & \text{if } \alpha \text{ is accepting} \\
    0 & \text{if } \alpha \text{ is rejecting}
\end{cases}
\end{align*}
Then, ${M}$ accepts $x$ iff $\tau_{{M}}(\sigma_{{M}}(x)) = 1$.
\end{defn}

Finally, we recall oracle Turing machines:

\begin{defn}\label{def:oracle_turing}
An oracle Turing machine is a Turing machine with an extra tape, the \textit{query tape}, and three extra distinct states: $q_{query},q_{yes}$ and $q_{no}$.
We say that an oracle Turing machine has an oracle for (or is relativized to) $L\subseteq\bb{W}$ if, when it writes a word $w$ on the query tape and enters the state $q_{query}$, its next state is $q_{yes}$, if $w\in L$, and $q_{no}$, if $w\notin L$.
\end{defn}

With these computation models in mind, we can define the (non-monotone versions of the) complexity classes we are interested in:

\begin{defn}
Define the following classes:
\begin{itemize}
\itemsep0em
    \item \bff{P} is the class of sets decidable by $DTM$s in polynomial time
    \item \bff{NP} is the class of sets decidable by $NTM$s in polynomial time
    \item \bff{PSPACE} is the class of sets decidable by $DTM$s in polynomial space
\end{itemize}
Furthermore, the polynomial-time hierarchy \cite{stockmeyer:73} is defined as $\bff{PH} := \cup_{k\geq0}\Sigma_k$, where:
\begin{itemize}
\itemsep0em
    \item $\Sigma_0 = \Pi_0 := \bff{P}$
    \item $\Sigma_{k+1} := \bff{NP}^{\Sigma_k}$ and $\Pi_{k} := \bff{co}\Sigma_k$
\end{itemize}
\end{defn}

We add the prefix \bff{F} to a complexity class \bff{C} to form $\bff{FC}$: the class of \textit{functions} computable under the resource restrictions of \bff{C}.
\subsection{Positivity and monotonicity}
Monotone complexity is commonly studied in a non-uniform setting, i.e., from the perspective of circuits. On the other hand, monotone uniform models of computation have remained mostly unexplored (see \cite{grigni:92,stewart:94,lautemann:96,lautemann:98,das:18,skapinakis:26}).
We introduce the notions of monotonicity and positivity. These are related, but different.

Let us start with monotonicity.
Given an ordering $\leq$ on $\bb{W}$, a set $A$ is \textit{monotone} if, whenever $x\leq y$ and $x\in A$, it also holds that $y\in A$.
Similarly, a function $F$ is \textit{monotone} if, whenever $x\leq y$, $F(x)\leq F(y)$.

\begin{exmp}\label{ex:hamiltonian}
Let $\tt{HCP}$ (Hamiltonian Cycle Problem) be the set of graphs containing a Hamiltonian cycle, i.e., a cycle through the graph visiting each vertex exactly once, and let \tt{MATCHING} be the set of graphs which contain a perfect matching.  
If $G\in\tt{HCP}$ and an edge is added to $G$, the graph obtained has a Hamiltonian cycle as well, as one preserves at least the cycle of $G$. 
Analogously, if $G\in\tt{MATCHING}$ and an edge is added to $G$, the graph obtained has a perfect matching as well.

Thus, \tt{HCP} and \tt{MATCHING} are monotone problems with respect to the relation: $G\leq G'$ iff $G$ and $G'$ have the same number of vertices and $G'$ has at least all the edges of $G$. 
\end{exmp}

Since we compute over words, not over abstract objects as graphs, we choose an ordering on $\bb{W}$ which can be seen as reflecting the given ordering when graphs are encoded as linearized adjacency matrices:

\begin{defn}[\cite{das:18}]
Define the partial order $\preceq$ on $\bb{W}$ as follows: 
$x\preceq y$ iff $|x| = |y|$ and, for $i=0,\cdots,|x|-1$, if $x(i) = 1$, then $y(i) = 1$.
This ordering is extended to Cartesian products of $\bb{W}$ as follows: $(x_1,\cdots,x_n)\preceq(y_1,\cdots,y_n)$ iff for all $1\leq i\leq n$, $x_i\preceq y_i$.
\end{defn}

For example, $001\preceq 101$, but $001\not\preceq 100$ and $0\not\preceq 11$.
Clearly, $\preceq$ respects the above intuition. If $x\preceq y$ encode two graphs $G$ and $G'$, then $|x|=|y|$ and $y$ contains a $1$ in every position where $x$ has a $1$. Thus, $G'$ and $G$ have the same number of vertices and $G'$ contains at least all the edges of $G$.

\begin{defn}\label{def:mC}
A set $A\subseteq \bb{W}$ is monotone if, whenever $x\in A$ and $x\preceq y$, $y\in A$.
A function $F:\bb{W}^n\to\bb{W}$ is \textit{monotone} if, whenever $\vec{x}\preceq\vec{y}$, $F(\vec{x})\preceq F(\vec{y})$.
For a complexity class (of functions) $\bff{C}$, denote by $\bff{mC}$ the class of functions in $\bff{C}$ that are monotone. 
\end{defn}

Note that a set $A\subseteq\bb{W}$ is monotone iff its characteristic function $1_A$ is a monotone function.

The above notions are \textit{semantic} and specify nothing about the machinery involved in deciding $A$ or computing $F$.
On the other hand, \textit{positive computation} refers to the study of computational models that are somehow restricted so that ``negative operations'' are not allowed.
The most natural setting for such a restriction is in Circuit Complexity, by considering monotone (or $\neg$-free) circuits:

\begin{defn}\label{def:circuits}
A monotone (or $\neg$-free) circuit is a circuit consisting only of input gates, constant gates ($0$ and $1$), $\wedge$ and $\vee$ gates, and an output gate, which, by convention, is the circuit's last gate.
A family of circuits $\{C_n\}_{n\geq 1}$ is \bff{P}-uniform if the function $1^n\mapsto C_n$, which, given a unary word of size $n$, returns a code of $C_n$, is computable in polynomial time.
A Boolean function $F$ is computed by a circuit family $\{C_n\}$ if, for all $x\in\bb{W}$, $F(x)=C_{|x|}(x)$.
\end{defn}

Now, while any monotone function can be computed by a monotone circuit family, a natural question to ask is whether the absence of negations has an impact on the size of the circuits obtained. In other words: are there monotone functions which can only be \textit{efficiently} computed when negations are allowed?
In $1985$, a positive answer to this question was given by Razborov \cite{razborov:85,razborov:85b}: \tt{MATCHING} cannot be computed by polynomial-sized monotone circuit families.

Given a complexity class $\bff{C}$, defined based on some computational model (e.g., Boolean circuits or Turing machines), we use \bff{posC} to denote its ``positive counterpart'', obtained by restricting the model defining \bff{C} so it cannot perform ``negative operations''. Following \cite{lautemann:96,lautemann:98}, we will keep the word ``monotone'' for the semantic notion of monotonicity.
While \bff{mC} is a formal definition, \bff{posC} requires one to fix a model of computation characterizing \bff{C}, and then decide what the relevant monotonicity restriction is.
This may lead to different candidates for the definition of \bff{posC}.
For the case of \bff{P}, the class \bff{posP} does enjoy a \textit{robustness of definition}, as it can be equivalently obtained by imposing natural monotonicity restrictions on a variety of computation models \cite[Theorem $2.1$]{lautemann:96}.

If \bff{mC} and \bff{posC} coincide, \cite{grigni:92} termed \bff{mC} a trivial class.
However, this notion of triviality depends on the choice of the model for $\bff{posC}$.
For example, if $\bff{posNP}$ is defined via monotone nondeterministic circuits, where negation gates are excluded entirely, then $\bff{posNP} =\bff{posP}\subsetneq \bff{mNP}$. On the other hand, if negation gates are allowed on the nondeterministic gates, one obtains that $\bff{posNP}=\bff{mNP}$ is trivial.
Therefore, we will not use this notation.
\section{Positive deterministic Turing machines}\label{def:positive_functions}
We define positive deterministic Turing machines (${posDTM}$) similarly to \cite{das:18}, but having accepting and rejecting states instead of a single halting state.
This will allow a more elegant definition of positive nondeterministic models.
Recall the definition of a $DTM$ as given in Definition \ref{def:deterministic_turing_machine}, and that we fixed the machine's alphabet to $\Sigma = \{\triangleright,\square,1,0\}$. 

We define below an ordering on configurations and instructions, which differs from the ordering of \cite{das:18} only in that we have to take care of the rejecting and accepting states. 
Informally, these are the three main principles of the ordering:
\begin{itemize}
\itemsep0em
    \item All states are incomparable amongst each other, except for $q_r$ and $q_a$;
    \item The alphabet symbols are incomparable as well, except for $0$ and $1$;
    \item The machine directions are all incomparable.
\end{itemize}

\begin{defn}\label{def:order}
Denote $Q\times \Sigma^k$ by $\frak{I}$ and $(Q\cup\{q_r,q_a\})\times (\Sigma\times\{L ,S ,R\} )^k$ by $\frak{O}$. Define the partial orders $\preceq_\frak{I}$ and $\preceq_\frak{O}$ as follows: 
\begin{enumerate}
\itemsep0em
    \item $(q,\sigma_1,\cdots,\sigma_k)\preceq_\frak{I} (q',\sigma'_1,\cdots,\sigma'_k)$ if:
    \begin{enumerate}
    \itemsep0em
        \item $q=q'$
        \item for $1\leq j\leq k$, either $\sigma_j =\sigma'_j$, or both $\sigma_j =0$ and $\sigma'_j=1$
    \end{enumerate} 
    \item $(q,\tau_1, d_1,\cdots,\tau_k,d_k)\preceq_\frak{O} (q',\tau'_1, d'_1,\cdots,\tau'_k,d'_k)$ if:
    \begin{enumerate}
    \itemsep0em
        \item either $q=q'$, or $q=q_r$ and $q'=q_a$
        \item for $1\leq j\leq k$, $d_j= d_j'$
        \item for $1\leq j\leq k$, either $\tau_j =\tau'_j$, or both $\tau_j =0$ and $\tau'_j=1$
    \end{enumerate}
\end{enumerate} 
\end{defn}

\begin{defn}\label{def:positive_DTM}
A $k$-tape ${posDTM}$ is a $k$-tape ${DTM}$ ${M}=(Q,\delta,q_0,q_a,q_r)$ for which $\delta: \frak{I}\rightarrow\frak{O}$ is monotone with respect to the partial orders $\preceq_\frak{I}$ and $\preceq_\frak{O}$. 
That is, whenever $I\preceq_\mathfrak{I} I'$, it holds that $ \delta(I)\preceq_\mathfrak{O} \delta(I')$.
\end{defn}

As an example, consider the following $posDTM$:

\begin{figure}[H]\label{fig:posDTM}
\centering
\begin{tikzpicture}[node distance = 3cm, on grid, auto]
    \node[state] (q_0) at (0,0) {$q_0$};
    \node[state] (q_1) at (4,1) {$q_a$};
    \node[state] (q_2) at (4,-1) {$q_r$};
    \path[->]
    (q_0) edge [loop above] node {$\triangleright\to \triangleright,R$}
    (q_0) edge [loop below] node[swap] {$\square\to 0,L$}
    (q_0) edge node[rotate=-13,below] {$0\to 0,S  $} (q_2) 
    (q_0) edge node[rotate=16,above,midway] {$1\to 1,S$} (q_1); 
\end{tikzpicture}  
\caption{\centering A 1-tape $posDTM$}
\end{figure}
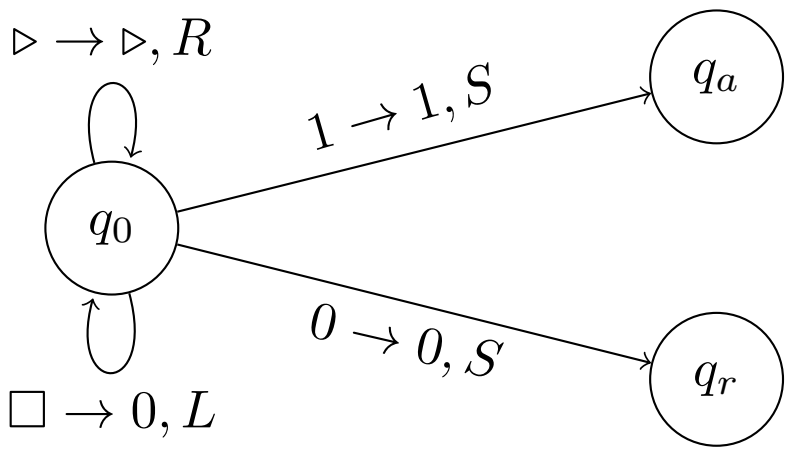

Written as a transition function, these instructions are:
\begin{align*}
    &\delta(q_0,\triangleright) = (q_0,\triangleright,R)\quad\delta(q_0,\square) = (q_0,0,L)&\\
    &\delta(q_0,0) = (q_r,0,S)\quad \delta(q_0,1) = (q_a,1,S)&
\end{align*}

Since $(q_0,\triangleright)$ is not $\preceq_\mathfrak{I}$-comparable with $(q_0,\square)$, the resulting instructions need not be comparable either. 
However, $(q_0,0)\preceq_\mathfrak{I}(q_0,1)$, so it must hold that $\delta(q_0,0)\preceq_\mathfrak{O}\delta(q_0,1)$. 
And indeed $(q_r,0,S)\preceq_\mathfrak{O}(q_a,1,S)$.

In general, the monotonicity restriction on the transition function of a ${posDTM}$ ensures that, if it writes a $1$ when scanning the bit $0$, it must also write a $1$ when scanning the bit $1$ in the same state -- the computation is \textit{monotone}.
It also ensures that the direction followed by the machine does not depend on whether the scanned bit is $0$ or $1$: ${posDTM}$s are \textit{oblivious} \cite{pippenger:79}.

Since the model defined above is not precisely the same as the one used in \cite{das:18}, we start by proving that they are equivalent. For this, let us briefly denote by $posDTM_{DO}$ the notion of $posDTM$ from Das and Oitavem \cite[Definition 5]{das:18}. These differ from our model only in that, instead of two final states, $q_r$ and $q_a$, a single terminal state $h$ is considered, with acceptance signalled by the output being $1$ and rejection by the output being $0$. The ordering on $posDTM_{DO}$ is defined as in Definition \ref{def:order}, but with $h$ incomparable with all other states.

\begin{prop}\label{prop:das_vs_me}
The following hold:
\begin{enumerate}
\itemsep0em
    \item A function $F:\bb{W}^n\to\bb{W}$ is computable by a $posDTM$ iff it is computable by a $posDTM_{DO}$
    \item A set is decidable by a $posDTM$ iff it is decidable by a $posDTM_{DO}$
\end{enumerate}
\end{prop}
\begin{proof}
The first item is simple to prove, since for a $posDTM$ to compute a function $F$ it must accept every input.
Consider the ``$\Leftarrow$'' direction and suppose that $F:\bb{W}^n\to\bb{W}$ is computable by a $posDTM_{DO}$ $M$. Construct an equivalent $posDTM$ $M'$ as follows: make a copy of all states and transitions of $M$, but replacing all connections of $M$ to $h$ with a connection of $M'$ to $q_a$; do not add in $M'$ any transition to the rejection state.
Since $h$ is incomparable with all other states in the definition of \cite{das:18}, and our $posDTM$ we do not need to add any transition to the rejecting state $q_r$, the monotonicity restriction of $M$ implies that $M'$ is a $posDTM$.

Now, regarding the second item, the difference between a $posDTM$s and a $posDTM_{DO}$ is that a $posDTM$ signals acceptance and rejection with the states $q_a$ and $q_r$, whereas a $posDTM_{DO}$ with the output bit.
``$\Leftarrow$'': If $A$ is decidable by a $posDTM_{DO}$ $M$, $1_A$ is computable by a $posDTM$ $M'$ by the first item. Now simply consider the $posDTM$ $M''$ which, implementing $M'$, further moves to $q_a$ if there is a $1$ in the output tape when $M'$s computation terminates, and to $q_r$ if there is a $0$. Then, $M''$ is a $posDTM$ deciding $A$.

Regarding the ``$\Rightarrow$'' direction, let $M$ be a $k$-tape $posDTM$ deciding $A$. 
Construct a $k+1$-tape $posDTM_{DO}$ $M'$ as follows: 
implement $M$ on the first $k$ tapes, leaving the tape head of the last tape in the first position after $\triangleright$;
replace all connections to $q_a$ with writing a $1$ on the last tape and entering the state $h$;
replace all connections to $q_r$ with writing a $0$ on the last tape and entering the state $h$.
Then, $A$ is also decidable by a $posDTM_{DO}$. 
\end{proof}

The above result shows not only that the two models $posDTM$ and $posDTM_{DO}$ are equivalent, but also that the change does not affect the complexity classes obtained.
Thus, we (re)obtain:

\begin{thm}[\cite{das:18}]\label{thm:posDTM_circuits}
The following are equivalent:
\begin{enumerate}
\itemsep0em
    \item Boolean functions computable by ${posDTM}$s that halt in polynomial time
    \item Boolean functions computable by $\bff{P}$-uniform circuit families of monotone circuits
\end{enumerate}
\end{thm}

An important point of this theorem is the uniformity condition. 
Circuits are not required to be $\bff{posP}$-uniform, but rather $\bff{P}$-uniform. The intuition here (also mentioned in \cite{grigni:92}) is that the uniformity condition is placed on the function $1^n\mapsto C_n$, which depends only on the \textit{size} of $1^n$, not on the value of its bits.

From the above correspondence, we may also define: 

\begin{defn}\label{def:posFP}
\bff{posP} is the class of sets decidable by ${posDTM}$s in polynomial time.
\bff{posFP} is the class of functions that can be computed by ${posDTM}$s in polynomial time.
\end{defn}

Before moving on, note that our model is also not exactly the same as the one defined in \cite{lautemann:96,lautemann:98}, where the states $q_r$ and $q_a$ can also be compared with all other states. For the reason why see \cite[Section 8.1]{skapinakis:26b}.
\subsection*{On the strength of positive functions}\label{sec:on_strength}
In this section we recall and extend some important properties of positive functions. For further background, see \cite{das:18,skapinakis:26,skapinakis:26b}.

First, positive functions are strong enough to perform pairing and unpairing:

\begin{prop}[Pairing \cite{skapinakis:26b}]\label{prop:pairing}
There exist \bff{posFP} functions $\pair{\,\cdot\,,\,\cdot\,}:\bb{W}^2\to\bb{W}$, and $(\,\cdot\,)_i:\bb{W}\to\bb{W}$ such that: for $i\in\{0,1\}$ and for $x_0,x_1\in\bb{W}$, $(\pair{x_0,x_1})_i = x_i$.
By convention, $\pair{x_0,\dots,x_n}$ abbreviates $\pair{x_0,\pair{x_1,\dots}\dots}$.
\end{prop}

The results below now concern the ability to simulate negative operations positively, when a positive machine has access to both the input, and its negation.

\begin{defn}\label{def:diamond}
Define the \bff{FP} function $\diamond :\bb{W}\to\bb{W}$ as: $\diamond(\eps) = \eps$, $\diamond(xi) = \diamond(x)\oplus i\oplus\neg i$, for $i\in\{0,1\}$.
Given $x\in\bb{W}$, $\diamond(x)$ is the \textit{interleaving} of $x$ with its negation.
When no confusion arises, we will simply denote $\diamond(x)$ by $\diamond x$, e.g., $\diamond 110 = 101001$.
For $\vec{x}\in\bb{W}^n$, we use $\diamond\vec{x}$ to denote the tuple $(\diamond x_1,\cdots,\diamond x_n)$.
\end{defn}

\begin{defn}\label{def:predictable}
Call a function $F:\bb{W}^n\to\bb{W}$ \textit{predictable} if there is $S\in\bff{posFP}$ such that, for every $\vec{x}\in\bb{W}^n$, $|F(\vec{x})|=|S(\vec{x})|$.
\end{defn}

The following is stated for predictable functions, but will in practice only be used for functions whose size is precisely a monotone polynomial in the size of the input.

\begin{thm}[\cite{skapinakis:26,skapinakis:26b}]\label{thm:diamond}
Let $F\in \bff{FP}$ be a \textit{predictable} function. 
Then, there exists a \bff{posFP} function $F'$ such that, for all $\vec{x}\in\bb{W}^n$, $F(\vec{x})=F'(\diamond\vec{x})$.
\end{thm}

Even when $\diamond$ is not available on all inputs, we may still recover some negative operations using only positive functions. We show two important examples:

\begin{lemm}[\cite{skapinakis:26b}]\label{lemm:leq_diamond} 
There is a \bff{posP} function $\chi_{\preceq}$ such that, for every $x,y\in\bb{W}$ such that $|x|=|y|$: $\chi_{\preceq}(\diamond x,y) = 1$ iff $x\preceq y$.
\end{lemm} 

Note that $x\preceq y$ is not monotone on $x$, but on $y$, which is why only $\diamond x$ is required. 
On the other hand, we can prove the dual version of the above:

\begin{lemm}\label{lemm:not_leq_diamond} 
There is a \bff{posP} function $\chi_{\not\preceq}$ such that, for every $x,y\in\bb{W}$ such that $|x|=|y|$: $\chi_{\not\preceq}(x,\diamond y) = 1$ iff $x\not\preceq y$.
\end{lemm} 
\begin{proof}
The function is essentially the negation of the above.
Note that $x\not\preceq y$ iff there is a position $i$ for which $x(i)=1$ and $y(i)=0$.
Then, defining $\chi_{\not\preceq}(x,z) = \bigvee_{i=0}^{|x|-1}(x(i)\wedge z(2i))$, we have that $\chi_{\not\preceq}(x,\diamond y) = \bigvee_{i=0}^{|y|-1}(x(i)\wedge \neg y(i))$, which is $1$ iff $x\not\preceq y$.
\end{proof}

Similarly to the previous function, note that $x\not\preceq y$ is now not monotone on $y$, but on $x$, which is why only $\diamond y$ is required.
\section{A logical characterization of \bff{mPH}}\label{sec:logical_characterization}
Similarly to how \bff{NP} and the levels of \bff{PH} can be characterized by applying operators to \bff{P}, we give such logical descriptions of the monotone counterpart of the polynomial-time hierarchy.

The first idea to obtain \bff{mNP} might be to consider a construction of the form $\exists\cdot\bff{posP}$. However, one has:

\begin{thm}\label{thm:exists_dont_help}
$\exists\cdot\bff{posP} = \bff{posP}$.\footnote{This statement is still true if one replaces \bff{posP} with \bff{mP}.}
\end{thm}
\begin{proof}
Let $A\in\exists\cdot\bff{posP}$ and let $B\in\bff{posP}$ such that $x \in A$ iff $\exists z\in\{0,1\}^{p(|x|)}\,:\, \pair{x,z} \in B$.
Since $\pair{\,\cdot\,,\,\cdot\,}$ is a monotone function and $B$ a monotone set, $\pair{x,z}\in B$ implies that $\pair{x,1^{|z|}}\in B$.
Thus, $\exists z\in\{0,1\}^{p(|x|)}\,:\, \pair{x,z} \in B$ is equivalent to $\pair{x,1^{p(|x|)}} \in B$.
Since $B\in\bff{posP}$, so is $A$.
\end{proof}

This remark, noticed also in \cite{grigni:92}, shows that, to capture \bff{mNP}, some form of ``negative operations'' has to be allowed on nondeterministic bits, as otherwise one remains in $\bff{posP}\subsetneq\bff{mNP}$. 
However, we don't want to allow negations as functions in our class, as there seems to be no elegant way of then controlling their use.
Thus, we rather introduce negations on an operator level, using Theorem \ref{thm:diamond}.

\begin{defn}\label{def:monotone_quantifiers}
Let $\bff{C}$ be any class of languages,
\begin{itemize}
    \itemsep0em
    \item $\exists^\diamond \cdot \bff{C}$ is the set of languages $A$ such that there is a \textit{monotone} polynomial $p:\bb{N}^n\to\bb{N}$ and a set $B\in \bff{C}$ such that
    \begin{align}
        &\vec{x} \in A \quad \Longleftrightarrow \quad \exists z\in\{0,1\}^{p(|\vec{x}|)}\,:\, \pair{\vec{x}, \diamond z} \in B&\tag{$\exists^\diamond\cdot\bff{C}$}
    \end{align}
    \item $\forall^\diamond \cdot \bff{C}$ is the set of languages $A$ such that there is a \textit{monotone} polynomial $p:\bb{N}^n\to\bb{N}$ and a set $B\in \bff{C}$ such that
    \begin{align}
        &\vec{x} \in A \quad \Longleftrightarrow \quad \forall z\in\{0,1\}^{p(|\vec{x}|)}\,\pair{\vec{x},\diamond z} \in B&\tag{$\forall^\diamond\cdot\bff{C}$}
    \end{align}
\end{itemize}    
\end{defn}

These will be the operators upon which the monotone levels of \bff{PH} will be built. The proofs below are heavily inspired by the proof of the triviality of \bff{mNP} from \cite{grigni:92}. As they all have similar flavours, we will prove only the result for \bff{mcoNP} and the levels $\bff{m}\Sigma_k$.

\begin{prop}\label{prop:mcoNP_logic}
$\bff{mcoNP} = \forall^\diamond\cdot\bff{posP}$.
\end{prop}
\begin{proof}
``$\Leftarrow$''\\
Suppose that $A\in \forall^\diamond\cdot\bff{posP}$ and let $B\in\bff{posP}$ be such that $x\in A$ iff $\forall z\in\{0,1\}^{p(|x|)}\,\pair{x,\diamond z} \in B$, for $p$ a monotone polynomial.
Clearly, $A\in\bff{coNP}$, so we just have to show that $A$ is monotone. For this, let $y\succeq x$ and let $z\in\{0,1\}^{p(|x|)}$.
Since $B\in\bff{posP}$, the pairing operation $\pair{\,\cdot\,,\,\cdot\,}$ is positive and, by assumption, $\pair{x,\diamond z} \in B$, it must also hold that $\pair{y,\diamond z} \in B$.
Thus, for every $z\in\{0,1\}^{p(|x|)}$, $\pair{y,\diamond z} \in B$.
From here, $y\in A$ as well, so $A$ is a monotone set.

``$\Rightarrow$''\\
Let $A\in\bff{mcoNP}$. Since, in particular, $A\in\bff{coNP}$, there is a monotone polynomial $p$ and a set $B\in \bff{P}$ such that $x\in A$ iff $\forall z\in\{0,1\}^{p(|x|)}\,\pair{x,z} \in B$.
Furthermore, since $A$ is monotone, we know that $x\in A$ iff $\forall y\succeq x$, $y\in A$.
From Theorem \ref{thm:diamond}, let $B'\in\bff{posP}$ be such that $\pair{x,z} \in B$ iff $\pair{\diamond x,\diamond z} \in B'$.
Then, altogether, we have that
\begin{align*}
    x\in A &\iff \forall y\succeq x,\,y\in A&\\
    &\iff \forall y\succeq x,\forall z\in\{0,1\}^{p(|y|)}\,\pair{y,z}\in B&\\
    &\iff \forall y\succeq x, \forall z\in\{0,1\}^{p(|x|)}\,\pair{\diamond y,\diamond z} \in B'&\\
    &\iff \forall y\in\{0,1\}^{|x|}, \forall z\in\{0,1\}^{p(|x|)}\,(x\not\preceq y\,\vee\,\pair{\diamond y,\diamond z} \in B')&\\
    &\iff  \forall y\in\{0,1\}^{|x|}, \forall z\in\{0,1\}^{p(|x|)}\,\underbrace{(\chi_{\not\preceq}(x,\diamond y) =1\,\vee\,\pair{\diamond y,\diamond z} \in B')}_{\pair{x,\diamond y\diamond z}\,\in\, B''\,\in\,\bff{posP}}&\\
    &\iff  \forall w\in\{0,1\}^{|x| + p(|x|)} \pair{x,\diamond w}\in B''& 
\end{align*}
which is in $\forall^\diamond \cdot\bff{posP}$ as desired.
\end{proof}

This is the \bff{mcoNP} version of Grigni and Sipser's insight on the triviality of \bff{mNP} \cite[Theorem 2.2]{grigni:92}: using the guessing mechanism of a nondeterministic machine, one guesses not only a witness, but a word to replace the input as well. The trick is that we then have access to both the guess and its negation.

\begin{thm}\label{thm:logical_characterization}
For each $k\geq1$, the following hold:
\begin{enumerate}
\itemsep0em
    \item $\bff{m}\Sigma_k = \exists^\diamond\cdot\forall^\diamond\cdots\bff{posP}$, with $k-1$ alternations of quantifiers
    \item $\bff{m}\Pi_k = \forall^\diamond\cdot\exists^\diamond\cdots\bff{posP}$, with $k-1$ alternations of quantifiers
\end{enumerate}
\end{thm}
\begin{proof}
Both ``$\Leftarrow$'' directions are simple. For example, if $A\in\forall^\diamond\cdot\exists^\diamond\cdots\bff{posP}$, with $k-1$ alternations of quantifiers, then $A\in\Pi_k$ and $A$ is monotone, so $A\in \bff{m}\Pi_k$.
The ``$\Rightarrow$'' directions can be proven by induction, with the second item being already proven for $k=1$.
We prove the first item for $k=2$, as the proof already contains all the necessary ingredients for the generalization. 

Let $A\in\bff{m}\Sigma_{2}$.
Since, in particular, $A\in\Sigma_{2}$, there is $B\in\bff{P}$ and monotone polynomials $p$ and $q$ such that: 
\begin{align*}
    &x\in A\iff\exists z_1\in\{0,1\}^{p(|x|)}\forall z_2\in\{0,1\}^{q(|x|)}\pair{x,z_1,z_2}\in B&
\end{align*}
Since $A$ is monotone, $x\in A$ iff there is $y\preceq x$ such that $y\in A$.
From Theorem \ref{thm:diamond}, let $B'\in\bff{posP}$ such that, for all $y,z_1,z_2\in\bb{W}$, $\pair{\diamond y,\diamond z_1,\diamond z_2}\in B'$ iff $\pair{y,z_1,z_2}\in B$.
Then,
\begin{align*}
    x\in A&\iff\exists y\preceq x: y\in A&\\
    &\iff \exists y\preceq x\exists z_1\in\{0,1\}^{p(|y|)}\forall z_2\in\{0,1\}^{q(|y|)}\pair{y,z_1, z_2}\in B&\\
    &\iff \exists y\preceq x\exists z_1\in\{0,1\}^{p(|x|)}\forall z_2\in\{0,1\}^{q(|x|)}\pair{\diamond y,\diamond z_1,\diamond z_2}\in B'&\\
    &\iff \exists y\in\{0,1\}^{|x|}\exists z_1\in\{0,1\}^{p(|x|)}\forall z_2\in\{0,1\}^{q(|x|)}&\\
&\qquad\qquad\qquad\qquad\qquad\underbrace{(\chi_\preceq(\diamond y,x)\wedge \pair{\diamond y,\diamond z_1,\diamond z_2}\in B')}_{\pair{x,\diamond y\diamond z_1,\diamond z_2}\,\in\, B''\,\in\,\bff{posP}}&\\
    &\iff \exists w\in\{0,1\}^{|x|+p(|x|)}\forall z\in\{0,1\}^{q(|x|)}\pair{x,\diamond w,\diamond z}\in B''&
\end{align*}  
so $A\in\exists^\diamond\cdot\forall^\diamond\cdot\bff{posP}$.
\end{proof}

From here it also follows:
\begin{thm}\label{thm:mPH_quantifiers}
$\bff{mPH}$ is the closure of \bff{posP} under the operators $\exists^\diamond$ and $\forall^\diamond$.
\end{thm}

The advantage of this description is that the ``negative operations'' that are required to obtain the classes $\bff{m}\Sigma_k$ and $\bff{m}\Pi_k$ are \textit{localized} to a single point in which they can be controlled.
While the presence of negations is still explicitly required, we will see below that the structure of this alternation of quantifiers can be simulated without negative operations via \textit{positive} alternating and oracle Turing machines.
\section{Positive alternating Turing machines}\label{sec:monotone_NTM}
In this section we introduce positive counterparts to alternating models of computation.

In Grigni and Sipser \cite{grigni:92}, positive versions of alternating Turing machines were introduced by making a distinction between the input and the work tapes. While a positive machine could not perform negative operations on its input tape, no restriction was placed on the work tapes.
This led to a variety of machine-based characterizations, including \bff{mNP}, \bff{mPH} and \bff{PSPACE}.

We define here new models where no negative operations are allowed at the transition relation level, and which yet characterize the same classes. These definitions are the natural extension of the model introduced in \cite{skapinakis:26} to allow for alternation.

First, we adopt the following notation:

\begin{defn}\label{def:transition_relation}
Suppose that $\delta$ is the transition relation of a Turing machine ${M} = (Q,\delta,q_0,q_r,q_a)$, which, given a configuration of ${M}$, always returns precisely \textit{two} next configurations.
We write $\delta = (\delta_0,\delta_1)$ if $\delta_0$ and $\delta_1$ are transition \textit{functions} which return, respectively, the two next configurations of $\delta$.
\end{defn}

Since the transition relation of a ${NTM}$ or $ATM$ can be assumed to always return two next configurations, the definition above can be used without loss of generality.

\begin{defn}\label{def:positive_non_det}
A $k$-tape ${posNTM}$ is a tuple ${M} = (Q,\delta,q_0,q_r,q_a)$, with $Q,q_0,q_a,q_r$ defined as in Definition \ref{def:turing_machine}, and such that $\delta = (\delta_0,\delta_1)$ is a transition relation with both $\delta_0$ and $\delta_1$ \textit{monotone} functions, with respect to the orders defined in Definition \ref{def:order}. 
\end{defn}

As it is very instructive, we recall the example given in \cite{skapinakis:26}:

\begin{figure}[H]\label{fig:posNTM}
\centering
\begin{tikzpicture}[node distance = 3cm, on grid, auto]
    \node[state] (q_0) at (3,0) {$q_0$};
    \node[state] (q_2) at (7,0) {$q_2$};
    \node[state] (q_1) at (-1,0) {$q_1$};
    \node (q_a) at (3,2) {$\vdots$};
    \path[->]
    (q_0) edge [bend left] node {$(i,\square)\mapsto (0,S,i,R)  $} (q_2)
    (q_2) edge [bend left] node {$(i,\square)\mapsto (1,R,i,R)$} (q_0)
    (q_0) edge [bend right] node[swap] {$(i,\square)\mapsto (1,S,i,R)  $} (q_1)
    (q_1) edge [bend right] node[swap] {$(i,\square)\mapsto (0,R,i,R)$} (q_0)
    (q_0) edge (q_a);
\end{tikzpicture}  
\caption{\centering A 2-tape positive non-deterministic Turing machine}
\end{figure}
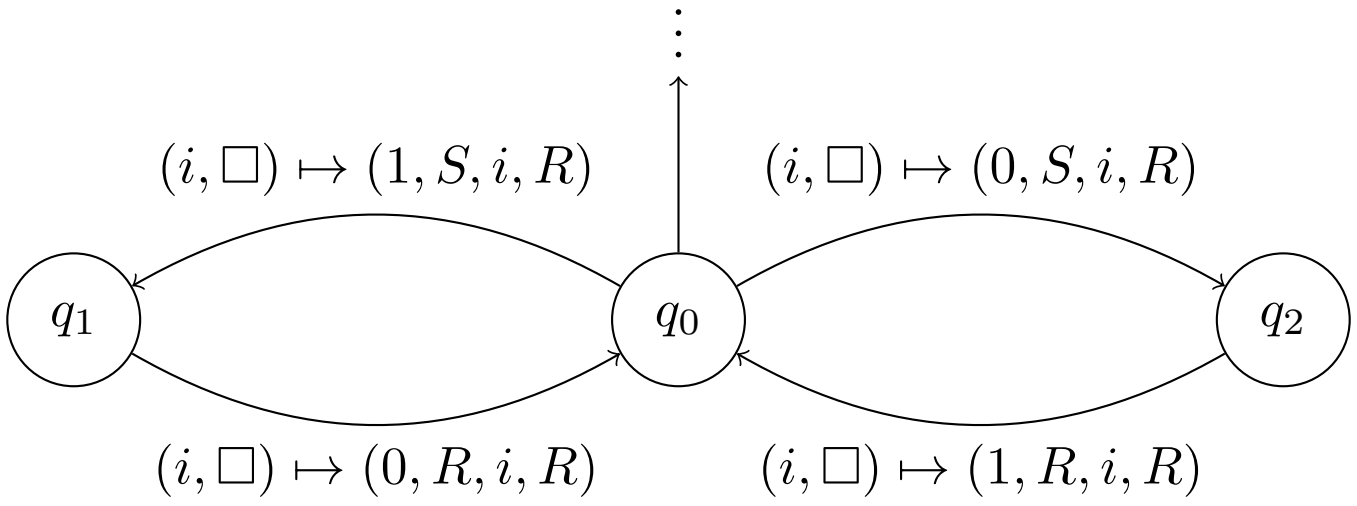

The \textit{non-deterministic} instruction happens at state $q_0$, where the machine may either go to state $q_1$ and write a $1$ on the work tape, or go to $q_2$ and write a $0$. 
One can check that, once an input of size $n$ has been read, the machine will have ``guessed'' $\diamond z$, for some word $z\in\{0,1\}^n$.

\begin{rmrk}
Even without \textit{explicitly} allowing negative operations, $posNTM$s can guess a bit and its negation.
\end{rmrk}

The generalization of a ${posNTM}$ to a ${posATM}$ suggests itself:

\begin{defn}\label{def:positive_atm}
A $k$-tape ${posATM}$ is a tuple ${M} = (Q,\delta,q_0,q_r,q_a)$, with $Q,q_0,q_a,q_r$ defined as in Definition \ref{def:atm}, and such that $\delta = (\delta_0,\delta_1)$ is a transition relation with both $\delta_0$ and $\delta_1$ \textit{monotone} functions, with respect to the orders defined in Definition \ref{def:order}. 
\end{defn}

Since the \textit{choice} of which type of nondeterminism to use (existential or universal) can be made to depend only on the input size, it is simple to characterize the levels of the polynomial-time hierarchy. One thus obtains the monotone analogue of the characterizations of $\Sigma_k$ and $\Pi_k$ using alternating Turing machines \cite{kozen:81}:

\begin{thm}\label{thm:mSigma_new_machine_model}
A set is in $\bff{m}\Sigma_k$ iff it is decidable by a ${posATM}$ in polynomial time, which performs at most $k-1$ alternations of existential and universal states and starts at an existential state.
\end{thm}
\begin{proof}
``$\Leftarrow$''\\
That such $posATM$s decide at most sets in $\Sigma_k$ follows from the fact that they are, in particular, $ATM$s and the characterization of $\Sigma_k$ based on counting alternation \cite{kozen:81}. Since these machines decide only monotone sets, they decide at most sets in $\bff{m}\Sigma_k$.

``$\Rightarrow$''\\
Follows from the logical characterization.
If $A\in \bff{m}\Sigma_k$, then $A\in \exists^\diamond\cdot\forall^\diamond\cdots\bff{posP}$, with $k-1$ alternations of quantifiers. The bounded $\diamond$-quantifiers structure can be implemented by a $posATM$, following the structure presented in Figure \ref{fig:posNTM}, which can then simulate the \bff{posP} procedure defining $A$.
\end{proof}

Analogously:

\begin{thm}\label{thm:mPia_new_machine_model}
A set is in $\bff{m}\Pi_k$ iff it is decidable by a ${posATM}$ in polynomial time, which performs at most $k-1$ alternations of existential and universal states and starts at a universal state.\footnote{Thus, the classes $\bff{m}\Pi_k$ are trivial in the sense of \cite{grigni:92}.}
\end{thm}

Furthermore:

\begin{thm}\label{thm:mPSPACE_new_machine_model}
A set is in $\bff{mPSPACE}$ iff it is decidable by a ${posATM}$ in polynomial time.
\end{thm}
\begin{proof}
``$\Leftarrow$''\\
Follows directly from the equality $\bff{PSPACE} = \bff{APTIME}$ \cite{kozen:81} and the fact that ${posATM}$s decide only monotone sets.

``$\Rightarrow$''\\
Let $A\in\bff{mPSPACE}$. Then, since $\bff{PSPACE}=\bff{APTIME}$ \cite{kozen:81}, let ${M}$ be an ${ATM}$ deciding $A$.
We may assume that ${M}$ starts the computation on $x\in\bb{W}$ by guessing $p(|x|)$ bits $q(|x|)$ many times, for $p$ and $q$ monotone polynomials, each time alternating between existential and universal quantifiers, forming a word $z$. Then, it runs a polynomial time procedure ${N}(x,z)$.

Consider ${M}'$ the ${posATM}$ which, before implementing ${M}(x)$, starts by guessing $\diamond y$, for $y\in\{0,1\}^{|x|}$, and then implements the guessing mechanism of ${M}$, but always guessing a bit and its negation: if forms a word $\diamond z$, instead of $z$.
Finally, instead of computing ${N}(x,z)$, it computes ${N}'(\diamond y,\diamond z)\wedge \chi_\preceq(\diamond y,x)$, where ${N}'$ is the ${posDTM}$ obtained from $N$ by Theorem \ref{thm:diamond}.

Since $x\in A$ iff there is $y\preceq x$ such that $y\in A$, ${M}'$ is a ${posATM}$ deciding $A$.
\end{proof}
\section{Positive oracle Turing machines}\label{sec:relativized_TM}
Finally, we define \textit{positive} oracle Turing machines. For this, we have to extend the ordering on configurations (see Definition \ref{def:order}) to the oracle states. This ordering is similar to the one introduced in \cite{skapinakis:26b}, but has the added condition to deal with the states $q_a$ and $q_r$.

\begin{defn}\label{def:positive_oracle_turing_machine}
For ${M}$ an oracle Turing machine, with oracle states $q_{query}$, $q_{yes}$ and $q_{no}$, define the partial orders $\preceq_\frak{I}$ and $\preceq_\frak{O}$ as follows: 
\begin{enumerate}
\itemsep0em
    \item $(q,\sigma_1,\cdots,\sigma_k)\preceq_\frak{I} (q',\sigma'_1,\cdots,\sigma'_k)$ if: 
    \begin{enumerate}
    \itemsep0em
        \item either $q=q'$, or $q=q_{no}$ and $q'=q_{yes}$
        \item for $1\leq j\leq k$, either $\sigma_j =\sigma'_j$, or $\sigma_j =0$ and $\sigma'_j=1$
    \end{enumerate}
    \item $(q,\tau_1, d_1,\cdots,\tau_k,d_k)\preceq_\frak{O} (q',\tau'_1, d'_1,\cdots,\tau'_k,d'_k)$ if:
    \begin{enumerate}
    \itemsep0em
        \item either $q=q'$, or $q=q_r$ and $q'=q_a$, or $q=q_{no}$ and $q'=q_{yes}$
        \item for $1\leq j\leq k$, $d_j= d_j'$
        \item for $1\leq j\leq k$, either $\tau_j =\tau'_j$, or both $\tau_j =0$ and $\tau'_j=1$
    \end{enumerate}
\end{enumerate}
\end{defn}

Essentially, just as for the states $q_r$ and $q_a$, the oracle states $q_{no}$ and $q_{yes}$ are comparable to each other (with $q_{no}$ smaller than $q_{yes}$), and all remaining states are incomparable as before.

\begin{defn}\label{def:posOTM}
A positive oracle Turing machine ($posOTM$) is an $OTM$ whose transition function is monotone with respect to the ordering defined in Definition \ref{def:positive_oracle_turing_machine}.
\end{defn}

This definition of monotonicity ensures the following property: 

\begin{prop}\label{prop:monotone_oracle_relativized}
If ${M}$ is a $posOTM$ and $A\subseteq\bb{W}$ is a monotone set, then the function computed by ${M}^A$ is monotone.   
\end{prop}
\begin{proof}
Consider the one-dimensional case and suppose that $M$ accepts $x$. 
Let $y\succeq x$.
Let $O_1,\cdots,O_m$ be the sequence of instructions followed by $M(x)$ until the first query state is reached.
Since the transition function $\delta$ of $M$ is monotone, it must hold that $M(y)$ follows a sequence of instructions $O_1',\cdots,O_m'$ such that, for each $1\leq i\leq m$, $O_i\preceq_\frak{O}O_i'$ -- in particular, this means that $M(y)$ travels through the same states as $M(x)$ until the first query.
This implies that, if $w$ is the first query made by $M(x)$, $M(y)$ will enter the query state at the $m$th step as well, with a query $w'\succeq w$.

Since $A$ is monotone, if $w\in A$, then $w'\in A$ as well.
Thus, if $O$ and $O'$ are the instructions followed by $M(x)$ and $M(y)$ after the query has been answered, it must also hold that $O\preceq_\frak{O}O'$, as a configuration containing $q_{yes}$ is greater than one containing $q_{no}$.

Continuing this analysis for the entire computation of $M(x)$ and $M(y)$, it follows that, if $O_{fin}$ and $O_{fin}'$ are the final instructions followed by $M(x)$ and $M(y)$, respectively, then $O_{fin}\preceq_\frak{O}O_{fin}'$.
Since $M$ accepts $x$, $M$ must also accept $y$.
\end{proof}

To see why the comparability of the oracle states is required, see \cite[Section 8.2]{skapinakis:26b}.

\begin{defn}\label{def:oracle_stuff}
Let \bff{C} be class of sets.
\begin{enumerate}
\itemsep0em
    \item $\bff{mNP}^\bff{C}$ denotes the class of sets decidable by oracle $posNTM$s, in polynomial time, when relativized to a set in \bff{C}
    \item $\bff{mcoNP}^\bff{C}$ denotes the class of sets decidable by oracle $posATM$s, with only universal states, in polynomial time, when relativized to a set in \bff{C}. 
\end{enumerate}
\end{defn}

Just as the original polynomial-time hierarchy can be built by successively relativizing $NTM$s, one should expect that such a characterization of its monotone version is possible, based on $posNTM$s. 
This is indeed possible, but:

\begin{thm}\label{thm:mNP_collapses}
$\bff{mNP}^\bff{mNP} = \bff{mNP}$.
\end{thm}
\begin{proof}
Let $L\in\bff{mNP}^\bff{mNP}$ be decided by a $posNTM$ machine $M$, with an oracle for $A\in\bff{mNP}$, running in polynomial time $p(n)$ and for which a computation path has size $q(n)$.

Assume w.l.o.g., that the $posNTM$ deciding $A$ starts its computation on a query $w$ by guessing $\diamond z$, for $z\in\{0,1\}^{r(|w|)}$, and then implements $N(w,\diamond z)$, for $N$ a $posDTM$.

We construct a $posNTM$ $M'$ deciding $L$ following essentially these steps:
\begin{enumerate}
\itemsep0em
    \item On input $x$, guess (the diamond of): $y\in\{0,1\}^{|x|}$ (the new input), $z_1\in\{0,1\}^{q(n)}$ (a computation path) and $z_2 \in\{0,1\}^{p(n)r(p(n))}$ (extra guesses).
    \item For each query $w_i$ encoded in $z_1$ -- there are at most $p(n)$ many of them --, run $N(w_i,\diamond z_2^i)$, for $z_2^i$ the $i$th collection of $r(p(n))$ bits of $z_2$
    \item Accept if:
    \begin{enumerate}
    \itemsep0em
        \item $y\preceq x$
        \item $z_1$ encodes an accepting computation path of $M$ on input $y$
        \item for all queries $w_i$ for which the guessed answer is ``yes'', $N(w_i,\diamond z_2^i)$ accepts
    \end{enumerate}
\end{enumerate}
Now, we just have to show that $M'$ is indeed a $posNTM$ and that it decides $L$.

\textbf{Step 1:} $M'$ is a $posNTM$.\\
Note that, once $M'$ has guessed $\diamond y$, $\diamond z_1$ and $\diamond z_2$, we can use Theorem \ref{thm:diamond} to simulate the functions which check whether $z_1$ encodes an accepting computation of $M$ on input $y$.
To check that $y\preceq x$ we simply compute $\chi_\preceq(\diamond y,x)$, so all that's left is the process with the queries. 
Since we have access to the $\diamond$ of all the relevant inputs, we may describe a non-monotone polynomial time procedure.
For each configuration $C_j$ (there are at most $p(n)$ many of them) encoded in the computation path $z_1$, compute the following conditions: ``if  $C_j$ is in a query state with query $w_j$ and the guessed answer is 'yes', then $N(w_j,\diamond z_2^j)$ accepts''.
If, for all configurations, this condition is met, \textbf{accept} $x$.\footnote{
Note that, in the word $z_1$, we will have to extract a query $w$ padded with ``useless information''. 
Thus, instead of directly computing $N(w_i,\diamond z_2^i)$ as $N'(\diamond w_i,\diamond  z_2^i)$, with $N'$ obtained from Theorem \ref{thm:diamond}, we rather first consider a \bff{P} machine $\tilde{N}$, which, receiving a (possibly padded) input $w$, say $\tilde{w}$, and receiving $\diamond z$, extracts the query $w$ from $\tilde{w}$ and implements $N(w,\diamond z)$.
From Theorem \ref{thm:diamond}, letting $\tilde{N}'$ be the machine obtained from $\tilde{N}$, we can check that $N(w,\diamond z)$ accepts by running $\tilde{N}'$ on the $\diamond$ of the encoded query and the extracted bits.}

\textbf{Step 2:} $M'$ decides $L$.\\
We rely on an interesting remark, particular to positive computation: if $\tilde{z_1}$ is a rejecting computation path of $M(y)$ and $z_1$ differs from $\tilde{z_1}$ in that it wrongly guessed that the oracle answered ``no'', then $z_1$ is also a rejecting computation path.
In other words:
\begin{quote}
If we find an accepting path where a guessed oracle answer is ``no'', we do not have to check that the guessed answer is correct.
\end{quote}
If the guess is not correct, i.e., if $z_1$ encodes the answer ``no'' (so some $w_i\notin A$), and yet $z_1$ still represents an accepting path of $M^A$, then there exists an accepting path of $M(y)$ (with the correct query answer), so we may accept the input.
This is why we only have to check the correctness of the queries where the guessed oracle answer is ``yes''.

To conclude, if $M$ accepts $x$, there is an accepting path of $M$ which will be guessed and verified by $M'$.
Conversely, if $M'$ accepts $x$, then it must have guessed an accepting computation path $z_1$ of $M(y)$, for some $y\preceq x$. 
The only worry might be that, in this guessed path, a wrong oracle answer was guessed.
However, the only queries that are not checked are those for which the answer encoded is ``no'', so, since $z_1$ wrongly encodes ``no'' and still represents acceptance, the computation path where the answer encoded is ``yes'', the correct one, must also be an accepting path. Due to the monotonicity of $M$. Thus, $M$ does accept $y$, and therefore $x$ as well.
\end{proof}

The above proof is interesting for anyone who has already tried to show that $\bff{NP}^\bff{NP} = \bff{NP}$. The ``natural proof'' of this breaks down precisely in the point where a \bff{NP} machine has to simulate the behaviour of the $\bff{NP}^\bff{NP}$ on the queries that the oracle for \bff{NP} answered with \textbf{no}.

This result shows that we cannot construct \bff{mPH} by relativizing only \bff{mNP} machines. Instead, we have:

\begin{thm}\label{thm:monotone_polynomial_time_hierarchy}
Define $\bff{m}\Sigma_0 = \bff{m}\Pi_0 := \bff{posP}$, $\bff{m}\Sigma_1 = \bff{mNP}$ and $\bff{m}\Pi_1 = \bff{mcoNP}$. Then, for each $k\geq 0$, the following hold:
\begin{enumerate}
\itemsep0em
    \item $\bff{m}\Sigma_{k+1} = \bff{mNP}^{\bff{m}\Pi_k}$ 
    \item $\bff{m}\Pi_{k+1} = \bff{mcoNP}^{\bff{m}\Sigma_k}$.
\end{enumerate}
\end{thm}
\begin{proof}
The lower bound follows from Theorem \ref{thm:logical_characterization}, since the alternating quantifier structure can be simulated by the nesting of oracles for \bff{mNP} (representing $\exists^\diamond$)and \bff{mcoNP} (representing $\forall^\diamond$). 

The upper bound follows from the fact that $\bff{mNP}^{\bff{m}\Pi_k}$ and $\bff{mcoNP}^{\bff{m}\Sigma_k}$ are contained, respectively, in $\Sigma_{k+1}$ and $\Pi_{k+1}$, and contain only monotone sets.
\end{proof}
\section{An application in recursion theory}\label{sec:application}
Theorem \ref{thm:mNP_collapses} turns out to have an interesting consequence for the recursion-theoretic characterization of \bff{mNP} given in \cite{skapinakis:26}: composition does not have to be restricted.
We recall only the necessary results here. For further background see \cite{clote:99,das:18,skapinakis:26}.

Given a class of functions $\cal{I}$ and of operators $\cal{O}$, $[\cal{I};\cal{O}]$ denotes the smallest class of functions containing $\cal{I}$ and closed under the operators in $\cal{O}$. $[\cal{I};\cal{O}]$ is a function algebra.

Recursion-theoretic approaches to complexity seek to find the operators \textit{characterizing} given computation resources in a machine-independent way \cite{cobham:65,bellantoni:92,leivant:91}.

\begin{defn}[Initial functions]
Let $m\cal{I}$ be the set containing the following functions:
\begin{align*}
    &S_i(x) = xi,\quad i=0,1&\text{ (successors)}&\\
    &\pi_j^n(x_1,\dots,x_n) = x_j,\quad1\leq j\leq n&\text{ (projections)}&\\
    &P(\eps) = \eps\qquad P(xi)=x,\quad i=0,1&\text{ (predecessor)}&\\
        &C_\epsilon(x, y, z) = 
    \begin{cases} 
        y & x = \eps\\
        z & \text{otherwise}
    \end{cases}&\text{ (conditional for $\eps$)}&\\
    &\wedge(x,y) = \min(x(0), y(0))&\text{ (conjunction)}&\\
    &\vee(x,y) = \max(x(0), y(0))&\text{ (disjunction)}&\\
    &x\#y = 1^{|x|\cdot |y|}&\text{ (smash)}&
\end{align*}
\end{defn}

\begin{defn}[Operators]\label{def:operators}\,
\begin{enumerate}
\item
$F$ is defined by \emph{composition} from $H$ and $\vec{G}$, written $F = {\sf COMP}[H,\vec{G}]$, if
\begin{align*}
&F(\vec{x}) = H(\vec{G}(\vec{x}))&
\end{align*}
\item
$F$ is defined by \emph{bounded recursion on notation} from $G,H$ and $B$, written $F = {\sf BRN}[G,H,B]$, if $|F(y,\vec{x})|\leq |B(y,\vec{x})|$ for all $y,\vec{x}$ and:
\begin{align*}
&F(\epsilon,\vec{x}) = G(\epsilon,\vec{x})&\\
&F(yi,\vec{x}) = H(yi,\vec{x}, F(y, \vec{x})),\,\, i \in \{0,1\}&
\end{align*}
\item
$F$ is defined by \emph{diamond disjunctive tree recursion} from $G$, written $F = \diamond{\sf TR}[\vee][G]$, if
\begin{align*}
&F(\epsilon,p,\vec{x}) = G(p,\vec{x})\vee 0&\\
&F(yi,p,\vec{x}) = F(y,p01,\vec{x})\vee F(y,p10,\vec{x}),\,\, i \in \{0,1\} &
\end{align*}
\item We denote by ${\sf COMP}_0$ the ${\sf COMP}$ scheme where the inner functions $\vec{G}$ are tree-recursion free.
\end{enumerate}
\end{defn}

Note that the scheme $\diamond{\sf TR}[\vee]$ is quite similar to the scheme ${\sf TR}[\vee]$ introduced in \cite{oitavem:11,oitavem:22}, but the \textit{pointers} $p$ are extended with $\diamond0=01$ and $\diamond1 = 10$ at each recursion step, instead of simply with $0$ and $1$. $\diamond{\sf TR}[\vee]$ is built precisely to capture the guessing mechanism of a $posNTM$.

\begin{thm}
The following hold:
\begin{enumerate}
    \item Let $pos\cal{C}:=[\cal{I};{\sf COMP},{\sf BRN}]$. Then, $pos\cal{C} = \bff{posFP}$ \cite{das:18}.
    \item Let $m\cal{S} := [\cal{I};{\sf COMP}_0,{\sf BRN},\diamond{\sf TR}[\vee]]$. Then, $m\cal{S} \equiv \bff{mNP}$ \cite{skapinakis:26}.
\end{enumerate}
\end{thm}

The first item is an equivalence between function classes. It states that a function $F$ is in \bff{posFP} iff it is in the algebra $pos\cal{C}$.
The second item it a statement about Boolean functions. It states that $F:\bb{W}^n\to\{0,1\}$ is in $[\cal{I};{\sf COMP}_0,{\sf BRN},\diamond{\sf TR}[\vee]]$ iff it is the characteristic function of a set in \bff{mNP}.

The point of considering restricted composition ${\sf COMP}_0$ is to address classes as \bff{NP}, which are not known to be closed under complement.
Forgetting about monotonicity for a moment, if one has access to $\neg$ in a function class, and to $1_{\tt{SAT}}$, then by simple composition one obtains the function $1_{\tt{SAT}^c}(x):=\neg(1_{\tt{SAT}}(x))$.
The restriction on composition in \cite{oitavem:11,oitavem:22} was introduced precisely to avoid this sort of construction and characterize \bff{NP}.

However, we are considering only monotone classes, and ``negative functions'' are not available. Thus, we have indeed the following improvement:

\begin{defn}
Redefine $m\cal{S}:=[\cal{I};{\sf COMP},{\sf BRN},\diamond{\sf TR}[\vee]]$, with no restriction on composition.
\end{defn}

\begin{thm}\label{thm:mNP_characterization}
$m\cal{S} = \bff{posFP}^{\bff{mNP}}$.
\end{thm}
\begin{proof}
``$\Rightarrow$''\\
The proof is by structural induction.
Since the initial functions of $m\cal{S}$ are all in \bff{posFP}, we just have to show that $\bff{posFP}^\bff{mNP}$ is closed under the operators {\sf COMP}, {\sf BRN}, and $\diamond {\sf TR}[\vee]$.
Regarding composition, suppose that $F(\vec{x}) = H(\vec{G}(\vec{x}))$.
If each function $G_1,\cdots,G_k$ and $H$ is in $\bff{posFP}^{\bff{mNP}}$, then so is $F$, as a $\bff{posFP}^\bff{mNP}$ machine can simply implement the machines computing them, using the result of $G_1(\vec{x}),\cdots,G_k(\vec{x})$ to implement the machine computing $H$.

Analogously, closure under {\sf BRN} follows precisely the same strategy as in \cite[Theorem 17]{das:18}.

Regarding, $\diamond{\sf TR}[\vee]$, suppose that $F = \diamond{\sf TR}[\vee](G)$ with $G\in m\cal{S}$.
Then, by induction, the function $G(p,\vec{x})\vee 0$ is in $\bff{posP}^\bff{mNP}\subseteq \bff{mNP}^\bff{mNP}  = \bff{mNP}$ (Theorem \ref{thm:mNP_collapses}). 
Therefore, for $y,p,\vec{x}\in\bb{W}$,
\begin{align*}
    &F(yi,p,\vec{x}) = F(y,p01,\vec{x})\vee F(y,p10,\vec{x}) = \cdots = \bigvee_{|q|=|yi|}G(p(\diamond q),\vec{x})\vee 0&
\end{align*}
so $F$ is computing an existential quantifier on a \bff{mNP} function.
Thus, $F\in\bff{mNP}^\bff{mNP} = \bff{mNP}$ as well.

``$\Leftarrow$''\\
First, note that $\bff{mNP}\subseteq m\cal{S}$ follows from \cite{skapinakis:26}.
Suppose that $F\in\bff{posFP}^\bff{mNP}$.
Then, $F$ is a predictable function (Definition \ref{def:predictable}), so, with $T\in pos\cal{C}\subseteq m\cal{S}$ the function returning its size, we have that
\begin{align*}
    &F(\vec{x}) = \bigoplus_{n=|T(\vec{x})|-1}^0 F(\vec{x})(n)&
\end{align*}
The computation of each bit $F(\vec{x})(n)$ is in $\bff{posP}^\bff{mNP} = \bff{mNP}$, so, since $\bff{mNP}\subseteq m\cal{S}$, we can compute $F$ by computing each of its bits individually and concatenating them using {\sf BRN}.
\end{proof}

As a consequence:

\begin{cor}
$[\cal{I};{\sf COMP},{\sf BRN},\diamond{\sf TR}[\vee]] \equiv \bff{mNP}$.
\end{cor}
\begin{proof}
The ``$\Leftarrow$'' implication follows directly from Theorem \ref{thm:mNP_characterization}. For the ``$\Rightarrow$'' implication, if $F\in m\cal{S}$ is a Boolean function, then, by Theorem \ref{thm:mNP_characterization}, $F\in\bff{posP}^\bff{mNP} \subseteq \bff{mNP}^\bff{mNP} = \bff{mNP}$ by Theorem \ref{thm:mNP_collapses}.
\end{proof}
\section{Conclusion}
The monotone analogue of the polynomial-time hierarchy shares many of its original properties (it allows for different natural characterizations from the perspective of logic, alternating Turing machines and oracle Turing machines), and yet it shows some interesting surprises: \bff{mNP} is low for itself! This property is not believed to be true for \bff{NP}, as it would imply the collapse of the polynomial time hierarchy.
At the heart of our characterizations is the ability to encode syntax using only positive functions and the ability to push negations to the input level.

The first application of these ideas came in Section \ref{sec:logical_characterization}, where we showed that \bff{mPH} and its levels can be characterized in the style of \cite{wrathal:76,stockmeyer:77}, using the operators $\exists^\diamond$ and $\forall^\diamond$.
These characterizations work by representing a guessing mechanism where both a word and its negation are guessed and by using the functions $\chi_\preceq$ and $\chi_{\not \preceq}$, which use the negative part of a guess to compare it with the original input. 
A natural direction of future research is to adapt these characterizations to obtain \textit{positive} versions of theories of Bounded Arithmetic \cite{buss:85}.

The models introduced in Section \ref{sec:monotone_NTM} show that it is possible to avoid \textit{explicitly} introducing negative operations as in \cite{grigni:92}, and still capture the power of monotone nondeterminism.
This gives new machine-based characterizations for the levels of \bff{mPH} from the perspective of $posATM$s and $posOTM$s and for \bff{mPSPACE} using $posATM$s. \bff{mPSPACE} may in turn also be defined as the class of sets decidable by ${posDTM}$s in polynomial space.\footnote{In polynomial space a ${posDTM}$ can run through all guesses $\diamond z$, by writing $\diamond 0^n$ when the computation starts, and use Theorem \ref{thm:diamond} to appropriately increase the value of each $\diamond z$. 
That is, the equality $\bff{PSPACE} = \bff{APTIME}$ also holds for monotone computation.}

With regards to relativized models of computation, in Section \ref{sec:relativized_TM} we introduced positive oracle Turing machines, with a restriction ensuring that, relativized to monotone oracles, $posOTM$s compute only monotone sets.
From the collapse $\bff{mNP}^\bff{mNP} = \bff{mNP}$ follows that the recursion-theoretic characterization of \bff{mNP} given in \cite{skapinakis:26} can be improved: no restrictions on composition are necessary.

The natural direction for future research is to see how far these ideas can be pushed to define natural models of monotone/positive computation (probabilistic machines, counting or threshold machines, (push-down) automata, etc).
For example, since the condition ``accept if more than half of the computations are accepting'' is a monotone construction, a machine-based characterisation of probabilistic classes as \bff{mPP} in the likes of \ref{thm:mSigma_new_machine_model} seems natural.
On the other hand, counting classes like $\# \bff{P}$ are naturally not monotone, since addition is not a monotone operation.\footnote{On inputs $x\preceq y$, the number of accepting computations can increase, and yet the output of the ``monotone $\#\bff{P}$'' machine, counting how many accepting configurations were found, may not be comparable between the inputs $x$ and $y$.}
Additionally, small logarithmic classes should be especially tricky to capture, since the formal model of a random access machine has an inherently non-monotone operation: random access.\footnote{If the input is $x=01$, then the $0$th bit of $x$ is $1$ and the $1$st is $0$. Thus, $x(0)\not\preceq x(1)$.}
\subsection*{Acknowledgements}
This work was funded by national funds through the FCT – Fundação para a Ciência e a Tecnologia, I.P., under the scope of the projects UIDB/00297/2020 (\url{https://doi.org/10.54499/UIDB/00297/2020}) and UIDP/00297/2020 (\url{https://doi.org/10.54499/UIDP/00297/2020}) (Center for Mathematics and Applications) and the FCT scholarship, reference 2022.10596.BD (\url{https://doi.org/10.54499/2022.10596.BD}).
\subsection*{Declaration of generative AI and AI-assisted technologies in the manuscript preparation process}
The author used Mistral's Vibe to search for typos in the text and the proofs. The errors identified were corrected by the author, who takes full responsibility for the content of the paper.
\newpage
\bibliographystyle{abbrv}
\bibliography{biblio}
\end{document}